\documentclass[onecolumn,superscriptaddress,prb, amsmath,amssymb, aps]{revtex4-2}
\usepackage[english]{babel}
\babelprovide[import=en]{en}
\usepackage{xcolor}
\usepackage{graphicx}
\usepackage{dcolumn}
\usepackage{bm}
\usepackage{svg}
\usepackage{float}

\usepackage{cancel}
\usepackage{soul}
\usepackage[caption=false]{subfig}
\usepackage{float}
\usepackage{hyperref}
\hypersetup{
  citecolor = {green},
  colorlinks = {true}, 
  urlcolor = {blue} 
}

\usepackage[dvipsnames]{xcolor}
\usepackage[todonotes={textsize=scriptsize}]{changes}
\definechangesauthor[name=Adam, color=ForestGreen]{AR}

\begin{document}

\title{
KPZ scaling of the dynamic structure factor of\\ a non-integrable one-dimensional Bose gas
}

\author{Bilal Alilou}
\email{bilal.alilou@lkb.upmc.fr}
\affiliation{Laboratoire Kastler Brossel, Sorbonne Universit\'{e}, CNRS, ENS-PSL Research University, 
Coll\`{e}ge de France; 4 Place Jussieu, 75005 Paris, France}

\author{Gabriel Bonillo}
\affiliation{Univ. Lille, CNRS, UMR 8523 – PhLAM – Laboratoire de Physique des Lasers Atomes et Mol\'ecules, F-59000 Lille, France}

\author{Nicolas Cherroret}
\email{nicolas.cherroret@lkb.upmc.fr}
\affiliation{Laboratoire Kastler Brossel, Sorbonne Universit\'{e}, CNRS, ENS-PSL Research University, 
Coll\`{e}ge de France; 4 Place Jussieu, 75005 Paris, France}

\author{Adam Ran\c con}
\email{adam.rancon@univ-lille.fr}  
\affiliation{Univ. Lille, CNRS, UMR 8523 – PhLAM – Laboratoire de Physique des Lasers Atomes et Mol\'ecules, F-59000 Lille, France}
\affiliation{Institut Universitaire de France}

\begin{abstract}
We investigate the dynamic structure factor of a weakly interacting, non-integrable 1D Bose gas at finite temperature. Starting from a microscopic hydrodynamic description, we compute the frequency-dependent phonon damping rate within the self-consistent Born approximation. In the low-momentum regime, we recover the characteristic scaling of the phonon linewidth with exponent $3/2$, associated with the Kardar–Parisi–Zhang (KPZ) universality class. Going beyond this scaling exponent, we determine the full frequency dependence of the dynamic structure factor by numerically solving a self-consistent integral equation. We find remarkably good agreement with the universal KPZ scaling function of Pr\"ahofer and Spohn, not only near the phonon peak but also in the tail, reproducing the exact decay with exponent $-7/3$. We show that this agreement is a direct consequence of the equivalence between the self-consistent Born approximation and the mode-coupling approximation for the KPZ equation. Our results thus provide a microscopic description of the emergence of KPZ scaling in the equilibrium dynamics of one-dimensional Bose gases.
\end{abstract}
\maketitle

\section{Introduction}

The notion of dynamical universality class captures the emergence of universal scaling laws in the macroscopic dynamics of interacting many-body systems, irrespective of their microscopic details. Close to equilibrium, its paradigmatic realization is the Hohenberg–Halperin classification of dynamic critical phenomena \cite{Hohenberg1977}, in which the relaxation of the order parameter is characterized by scaling laws governed solely by symmetries and conservation laws. Far from equilibrium, a comparable organizing principle is embodied by non-thermal fixed points \cite{Berges2008, Pruefer2018, Erne2018, Chantesana2019, Mikheev2019, Gliott2024, Bornens2026}. The Kardar–Parisi–Zhang (KPZ) universality class \cite{KPZ1986} stands as a third paradigm. Originally introduced to describe  the stochastic growth of interfaces, it has since been shown to govern the dynamics of a broad range of systems, from classical stochastic processes to turbulent liquid crystals, with known scaling functions depending on the initial condition \cite{BaikRains2000, PS2004}. In quantum many-body physics, KPZ scaling has recently been identified in several settings, including SU(2)-symmetric Heisenberg spin chains \cite{Ljubotina2019, Scheie2021, Wei2022}, driven-dissipative exciton-polariton condensates \cite{Kai2015, Squizzato18, Fontaine2022}, and the growth of entanglement in random unitary circuits \cite{Nahum2017}. 

In the context of quantum gases, the dynamic structure factor $S(k,\omega)$ of one-dimensional (1D) Bose gases  
is well understood within the integrable Lieb–Liniger model. At zero temperature, it exhibits power-law singularities along the Lieb  modes \cite{Khodas2007}, while at finite temperature it takes the form of a broad continuum between these modes \cite{Panfil2014, Fabbri2015}. 
Realistic gases, however, are never exactly integrable: the presence of a lattice, finite-range interactions, or transverse excitations can all break integrability. It has been proposed that, in this case, the finite-temperature  dynamics of the equilibrated gas belongs to the KPZ class \cite{Beijeren2012, Kulkarni2013, Kulkarni2015}. 
Within this picture, each sound mode is governed by a stochastic Burgers equation, which is equivalent to a KPZ equation for an effective interface height whose slope represents the density fluctuations. As a consequence, the phonon peak of $S(k,\omega)$ acquires an anomalous width $\gamma_k\propto|k|^{3/2}$, and its lineshape is described by the Pr\"ahofer–Spohn scaling function \cite{PS2004}, corresponding to the stationary (Brownian) initial condition of the KPZ problem. Experimentally, signatures of  KPZ phonon damping have been reported in \cite{Cataldini2025}.

To date, this connection has been investigated primarily through numerical simulations of the classical-field (Gross–Pitaevskii) dynamics on a lattice, where integrability is broken by a finite lattice spacing \cite{Kulkarni2013, Kulkarni2015}. These studies found a linewidth exponent very close to $3/2$ and good agreement with the Pr\"ahofer–Spohn function. In such a comparison, however, the emergence of universality remains difficult to probe: the hydrodynamic mapping relies on dissipation and noise that are added phenomenologically, and it remains unclear to what extent the observed behavior depends on the specific mechanism by which integrability is broken. This motivates the development of theoretical approaches in which the characteristic features of KPZ emerge directly from the intrinsic low-energy quantum hydrodynamics of 1D Bose gases. Addressing this question is the main objective of this work.

Starting from the Popov density-phase action for the Bose gas, we calculate the finite-temperature phonon self-energy within a diagrammatic expansion. 
As a standard one-loop evaluation is ill-defined in one dimension owing to the resonant character of the interaction for a linear dispersion,  we employ a self-consistent Born approximation à la Andreev \cite{Andreev1980,Samokhin1998}. 
This approach allows us not only to recover the characteristic anomalous scaling $\gamma_k\propto |k|^{3/2}$ of the on-shell phonon damping rate, previously derived using nonequilibrium approaches \cite{Buchhold2015, Duval2023, Duval2025, Alilou2026}, but also to derive a self-consistent integral equation for the full, frequency-resolved damping rate and, in turn, for
 the dynamic structure factor $S(k,\omega)$. Solving this equation numerically, we find excellent agreement with the Pr\"ahofer–Spohn KPZ function,  including its characteristic $|\omega|^{-7/3}$ tail. We argue that this agreement is due to the equivalence between the self-consistent Born approximation and the mode-coupling approximation of KPZ.  Finally, by exploiting the relation between density and phase fluctuations in the Bose gas, we confirm the correspondence between density fluctuations and the slope of the KPZ height field, on the one hand, and between phase fluctuations and the KPZ height field itself, on the other.

\section{Dynamic structure factor at finite temperature}

The aim of the present work is to compute the dynamic structure factor of a non-integrable weakly-interacting one-dimensional Bose gas at finite temperature. For a homogeneous system at equilibrium, the latter is formally defined as the Fourier transform of the correlation function of density fluctuations \cite{FetterWalecka1971, Dupuis2023}:
\begin{equation}
    S(k,\omega) \equiv \int_{-\infty}^{\infty}\text{d}t\int_{-\infty}^\infty\text{d}x~e^{i(\omega t-kx)}\langle\hat\rho(x,t)\hat\rho(0,0)\rangle_c,
\end{equation}
where $\hat\rho(x,t)$ is the density operator. Here, angular brackets denote averaging over the grand-canonical statistical ensemble at temperature $T\equiv 1/\beta$ and the subscript $c$ stands for the connected correlator, i.e., $\langle\hat\rho(x,t)\hat\rho(0,0)\rangle_c = \langle\hat\rho(x,t)\hat\rho(0,0)\rangle-\rho_0^2$, where $\rho_0\equiv\langle\hat\rho(x,t)\rangle$ is the mean gas density.

The dynamic structure factor describes the spectrum of density fluctuations at equilibrium. It thus obeys a fluctuation-dissipation relation given by \cite{FetterWalecka1971, Altland2010, Dupuis2023}
\begin{equation}
    S(k,\omega) = 2[n(\omega)+1]\operatorname{Im}\chi^R(k,\omega),
    \label{eq:FluctuationDissipation}
\end{equation}
where $n(\omega) \equiv [\exp(\beta\omega)-1]^{-1}$ is the Bose-Einstein distribution with $\hbar = 1$, and $\chi^R(k,\omega)$ is the Fourier representation of the retarded susceptibility $\chi^R(x,t)$, defined as
\begin{equation}
    \chi^R(x,t) \equiv i\Theta(t)\langle[\hat\rho(x,t),\hat\rho(0,0)]\rangle.
\end{equation}
The latter describes the linear response of the system to external perturbations, where the Heaviside step function $\Theta(t)$ ensures causality. The fluctuation-dissipation relation gives a direct method for computing $S(k,\omega)$ from the knowledge of $\chi^R(k,\omega)$. At finite temperature, the retarded susceptibility can be accessed through standard quantum field theory methods within the Matsubara formalism that we shall adopt here. This approach has the advantage of transforming a complex dynamical problem with thermal effects into a purely statistical one through a rotation to imaginary time $\tau = it$. By introducing the Matsubara susceptibility $\chi(k,i\Omega_n)$ as
\begin{equation}
    \chi(k,i\Omega_n) \equiv \int_{0}^{\beta}\text{d}\tau\int\text{d}x~e^{i(\Omega_n\tau-kx)}\langle T_{\tau}\hat\rho(x,\tau)\hat\rho(0,0)\rangle_c,
\end{equation}
where $T_{\tau}$ is the imaginary-time ordering operator, the retarded susceptibility can then be computed from the latter by returning to real time through analytic continuation as $\chi^R(k,\omega) = \chi(k,i\Omega_n\rightarrow\omega+i0^+)$. Within this framework, the Matsubara susceptibility can be computed via standard diagrammatic and perturbative methods, and integrations over continuous internal frequencies are simplified to sums over discrete Matsubara frequencies $\Omega_n$.

\section{Matsubara quantum field theory of the 1D Bose gas}

Throughout this work, we consider a weakly interacting one-dimensional Bose gas, corresponding to $\rho_0\xi\gg1$, where $\rho_0$ is the mean density and $\xi \equiv 1/\sqrt{4mg\rho_0}$ is the healing length with $g$ the bare contact interaction strength. In one dimension, this condition describes a high-density regime.
To account for the intrinsically strong quantum and thermal fluctuations of the 1D Bose gas, we adopt a hydrodynamic density-phase representation \`a la Popov \cite{Popov1972,popovTheoryOnedimensionalBose1977,Popov_book2,Popov_book1}, well justified under the above condition \cite{Mora2003}. Our starting point is the grand-canonical partition function
\begin{equation}
    \mathcal{Z} = \int\mathcal{D}[\psi,\psi^*]e^{-S_E[\psi,\psi^*]},
\end{equation}
where the imaginary-time Euclidean action is given by (we use $\hbar=k_B=1$ in the following)
\begin{equation}
    S_E[\psi,\psi^*] = \int_{x,\tau}\left[\psi^*\left(\partial_\tau-\frac{\partial_x^2}{2m}-\mu\right)\psi+\frac{g}{2}|\psi|^4\right].
\end{equation}
Here, $\int_{x,\tau} \equiv \int_0^L\text{d}x\int_0^\beta\text{d}\tau$, where $\beta$ is the inverse temperature and $L$ the system size.
The thermodynamic limit $L\to\infty$ will be taken at the end of the calculations. We now introduce the Madelung transform \cite{Popov1972, Mora2003, Bouchoule2011}
\begin{equation}
    \psi(x,\tau) = e^{i\theta(x,\tau)}\sqrt{\rho_0+\delta\rho(x,\tau)},
\end{equation}
and expand the action up to second order in the density fluctuations $\delta\rho$. We get the hydrodynamic form of the action:
\begin{equation}\begin{split}
    S_E[\theta,\delta\rho] = &-\beta L\left(\mu\rho_0-\frac{g}{2}\rho_0^2\right)+\int_{x,\tau}\left(g\rho_0-\mu\right)\delta\rho
    +S_2[\theta,\delta\rho]+\mathcal{O}\left(\left(\delta\rho/\rho_0\right)^3\right),
\end{split}\end{equation}
where
\begin{equation}\begin{split}
    S_2[\theta,\delta\rho] = \int_{x,\tau}\Big[&i\delta\rho\partial_\tau\theta+\frac{\rho_0}{2m}(\partial_x\theta)^2+\frac{1}{8m\rho_0}(\partial_x\delta\rho)^2 +\frac{g}{2}\delta\rho^2+\frac{1}{2m}\delta\rho(\partial_x\theta)^2\Big].
\end{split}\end{equation}
At the mean-field level, we determine $\rho_0$ by minimizing the action in the absence of fluctuations. The resulting saddle-point condition yields $\rho_0=\mu/g$, thereby canceling the term linear in $\delta\rho$. 
In Fourier space, the fluctuating part of the action can be recast as
\begin{equation}\begin{split}
    S_2 = &~\frac{1}{2}\int_K\Big[~\Omega_n(\delta\rho_{-K}\theta_K-\theta_{-K}\delta\rho_K)+\frac{\rho_0k^2}{m}\theta_{-K}\theta_K+(g+\frac{k^2}{4m\rho_0})\delta\rho_{-K}\delta\rho_K\Big]\\
    &-\int_{K_1,K_2,K_3}\frac{k_1k_2}{2m}\theta_{K_1}\theta_{K_2}\delta\rho_{K_3}\delta_{K_1+K_2+K_3,0},
\end{split}\end{equation}
where we have introduced the Fourier transforms
\begin{equation}
    \theta(x,\tau) = \int_K e^{i(kx-\Omega_n\tau)}\theta_K~\mbox{,}~\delta\rho(x,\tau) = \int_K e^{i(kx-\Omega_n\tau)}\delta\rho_K,
\end{equation}
together with the shorthand notations $K \equiv (k,i\Omega_n)$, $\int_K \equiv (\beta L)^{-1}\sum_k\sum_{\Omega_n}$ and $\delta_{K,K'} \equiv \beta L\delta_{k,k'}\delta_{\Omega_n,\Omega_{n'}}$. Here, $\Omega_n\equiv{2\pi n}/{\beta}$, with $n\in\mathbb{Z}$, denote the discrete Matsubara frequencies. 

\subsection{Effective action for the phase}

We now introduce linear sources coupled to the density and phase fields in the Fourier representation of the hydrodynamic partition function. This defines the generating functional
\begin{equation}
    \mathcal{Z}[J^\theta,J^\rho] = \int\mathcal{D}[\theta,\delta\rho]e^{-S_E[\theta,\delta\rho]-\int_K\left[J^\theta_{-K}\theta_K+J^\rho_{-K}\delta\rho_K\right]},
\end{equation}
from which the Matsubara susceptibility can be computed as 
\begin{equation}
    \chi(k,i\Omega_n) = \langle\delta\rho_{-K}\delta\rho_K\rangle = \left.\frac{\delta\ln\mathcal{Z}[J^\theta,J^\rho]}{\delta J^\rho_{-K}\delta J^\rho_K}\right\rvert_{J^\theta,J^\rho=0}.
    \label{eq:defSkomega}
\end{equation}
Following the approach of Lange, Kopietz and Kreisel \cite{Lange2012}, we integrate out the density fluctuations to obtain an effective theory solely in terms of the phase field. This integration can be performed analytically because the action is Gaussian in $\delta\rho$, even in the presence of the source terms. The associated generating functional reads
\begin{equation}\begin{split}
    \mathcal{Z}[J^\theta,J^\rho] =&\int\mathcal{D}[\theta]e^{-S_{\text{eff}}[\theta]-\int_K\left(J^\theta_{-K}-\frac{\Omega_n}{g_k}J^\rho_{-K}\right)\theta_K+\frac{1}{2}\int_K\frac{1}{g_k}J^\rho_{-K}J^\rho_K-\frac{1}{2}\int_{K_1,K_2,K_3}'\frac{k_1k_2}{mg_{k_3}}\theta_{K_1}\theta_{K_2}J^\rho_{K_3}}
    \label{eq:Zphase}
\end{split}\end{equation}
where $g_k\equiv g(1+k^2\xi^2)$ is the momentum-dependent interaction parameter. The resulting effective action for the phase field is
\begin{equation}\begin{split}
    S_{\text{eff}}[\theta] =~ &\frac{1}{2}\int_KG_0^{-1}(K)\theta_{-K}\theta_K+\frac{1}{3!}\int_{K_1,K_2,K_3}'\Gamma^{(3)}_0(K_1,K_2,K_3)\theta_{K_1}\theta_{K_2}\theta_{K_3}\\
    &+\frac{1}{4!}\int_{K_1,K_2,K_3,K_4}'\Gamma^{(4)}_0(K_1,K_2,K_3,K_4)\theta_{K_1}\theta_{K_2}\theta_{K_3}\theta_{K_4}.
    \label{eq:Seff}
\end{split}
\end{equation}
In this relation, we have defined for compactness the primed integration measure as
$\int_{K_1,\ldots,K_p}' \equiv
\int_{K_1,\ldots,K_p}
\delta_{\sum_{j=1}^p K_j,0}$, where $\delta_{\sum_j K_j,0}$ enforces conservation of both momentum and Matsubara frequency.
The bare inverse propagator and the symmetrized three-point and four-point vertices are given by
\begin{equation}
\begin{split}
    G_0^{-1}(K) &= \frac{\epsilon_k^2+\Omega_n^2}{g_k},\\
     \Gamma^{(3)}_0(K_1,K_2,K_3) &= \frac{k_1k_2\Omega_{n_3}}{mg_{k_3}} +(K_2\longleftrightarrow K_3)+(K_1\longleftrightarrow K_3),\\
     \Gamma^{(4)}_0(K_1,K_2,K_3,K_4) &= -\frac{k_1k_2k_3k_4}{m^2g_{k_1+k_2}}
    +(K_2\longleftrightarrow K_3)+(K_2\longleftrightarrow K_4),
\end{split}
\end{equation}
where $\epsilon_k \equiv c|k|\sqrt{1+k^2\xi^2}$ is the Bogoliubov dispersion relation with the speed of sound $c \equiv 2g\rho_0\xi$. 
Combining Eqs. \eqref{eq:defSkomega} and \eqref{eq:Zphase}, we obtain the following expression for the Matsubara density susceptibility:
\begin{equation}
    \chi(k,i\Omega_n) = \frac{1}{g_k}\left(1-\frac{\Omega_n^2}{g_k}\langle\theta_{-K}\theta_K\rangle\right),
    \label{eq:SkMatsubara}
\end{equation}
where angular brackets denote an average over the effective phase action,
\begin{equation}
    \langle\dots\rangle \equiv \int\mathcal{D}[\theta]\dots\exp(-S_{\text{eff}}[\theta])/\int\mathcal{D}[\theta]\exp(-S_{\text{eff}}[\theta]).
\end{equation}
In deriving Eq. \eqref{eq:SkMatsubara}, we have neglected higher-order phase correlators, such as $\langle\theta_{K_1}\theta_{K_2}\theta_{K_3}\rangle$ and $\langle\theta_{K_1}\theta_{K_2}\theta_{K_3}\theta_{K_4}\rangle$, which give subleading contributions in the low-energy regime of the weakly interacting Bose gas.

\subsection{Spectral representation of Green functions}

The computation of the density susceptibility requires knowledge of the two-point correlator
\begin{equation}
    G(k,i\Omega_n) \equiv \langle\theta_{-K}\theta_K\rangle.
\end{equation}
It is convenient to express this correlator at a generic complex frequency $z$ in terms of its spectral function $B(k,\omega)$:
\begin{equation}
    G(k,z) = \int_{-\infty}^\infty\frac{\text{d}\omega}{2\pi}\frac{B(k,\omega)}{\omega^2-z^2}.
    \label{eq:SpectralG}
\end{equation}
The Matsubara correlator is recovered as $G(K)= G(k,z=i\Omega_n)$, while the retarded correlator follows from the analytic continuation $z\to\omega+i0^+$, namely $G^R(k,\omega)=G(k,\omega+i0^+)$. The spectral function is then related to the imaginary part of the retarded correlator through
 $B(k,\omega)=2\omega\operatorname{Im}G^R(k,\omega)$.

To account for interaction effects, we introduce the self-energy $\Sigma(K)$ through the Dyson equation
\begin{equation}
    G^{-1}(K) = G_0^{-1}(K)+\Sigma(K).
    \label{eq:Dyson}
\end{equation} 
In terms of the retarded self-energy, the spectral function can be expressed as
\begin{equation}
B(k,\omega) = \frac{g_k\gamma(k,\omega)}{\left[\frac{\omega^2-\epsilon_k^2}{2\omega}-\Delta\epsilon(k,\omega)\right]^2+\gamma^2(k,\omega)},
\end{equation}
where
\begin{equation}
\begin{aligned}
      \gamma(k,\omega) &= -\frac{g_k}{2\omega}\operatorname{Im}\Sigma(k,\omega+i0^+),\\ 
    \Delta\epsilon(k,\omega) &= \frac{g_k}{2\omega}\operatorname{Re}\Sigma(k,\omega+i0^+)  
\end{aligned}
\label{eq:defgamma}
\end{equation}
are respectively the quasi-particle damping rate and the correction to the excitation energy. In particular, $\gamma(k,\omega)$ is even in both $k$ and $\omega$.

At the Gaussian level, where only the quadratic contribution to $S_{\text{eff}}$ is retained, the full propagator reduces to its bare counterpart, $G(K)=G_0(K)$. The corresponding spectral function consists of two sharp peaks at the Bogoliubov excitation energies:
\begin{equation}
\label{eq:B0def}
    B_0(k,\omega) = \pi g_k\left[\delta(\omega-\epsilon_k)+\delta(\omega+\epsilon_k)\right].
\end{equation}
In the presence of interactions, these sharp spectral peaks acquire a finite width due to the damping of the elementary excitations. When the system supports well-defined quasi-particles, the spectral function remains strongly peaked around their characteristic energies. In the low-energy regime, the elementary excitations are phonons, and the dispersion correction $\Delta\epsilon(k,\omega)$ accounts for the renormalization of the speed of sound. In the following, we neglect this renormalization and approximate the excitation energy by its phononic form $\epsilon_k+\Delta\epsilon(k,\omega)\simeq c|k|$ at low momenta $|k|\xi\ll1$. 
Close to the quasi-particle resonances, $\omega\simeq\pm\epsilon_k$, the spectral function can therefore be approximated by
\begin{equation}
    B(k,\omega) \simeq \frac{g_k\gamma(k,\omega)}{(|\omega|-c|k|)^2+\gamma^2(k,\omega)}.
    \label{eq:Bdressed}
\end{equation}

Finally, combining Eqs.~\eqref{eq:FluctuationDissipation} and \eqref{eq:SkMatsubara}, we obtain the following expression for the dynamic structure factor in the high-temperature regime $|\omega|\ll T$:
\begin{equation}
    S(k,\omega) \simeq \frac{T}{g_k}\frac{\gamma(k,\omega)}{(|\omega|-c|k|)^2+\gamma^2(k,\omega)}.
    \label{eq:Skw}
\end{equation}

\section{Phonon damping in the self-consistent Born approximation}

\subsection{Self-energy}

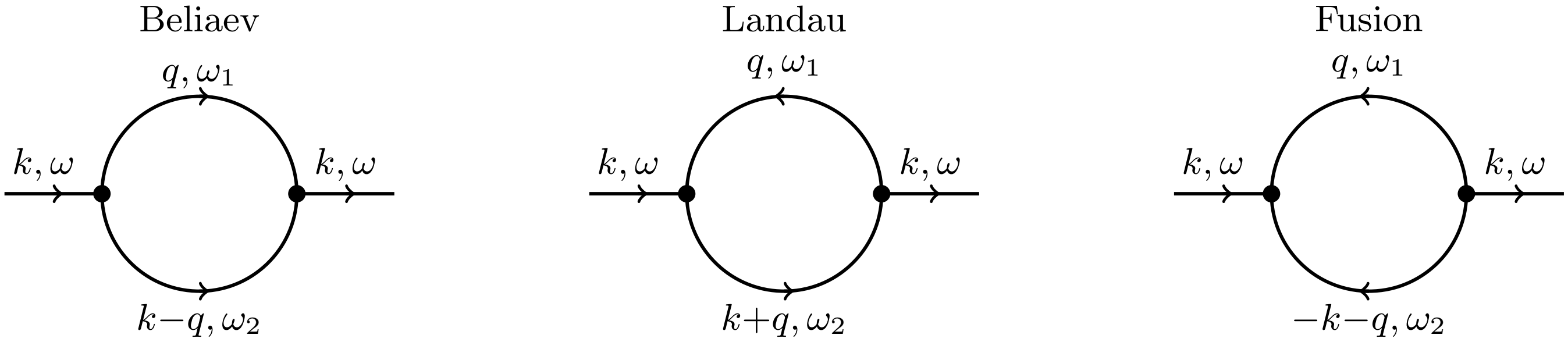
\begin{figure*}[t]
    \centering
    \resizebox{\textwidth}{!}{%
    \begin{tikzpicture}[line width=1.pt, every node/.style={scale=1.2}]
      \tikzset{
        phonon/.style={line width=1.pt},
        vertex/.style={fill=black, circle, inner sep=1.5pt}
      }
    
      \begin{scope}[shift={(0,0)}]
        \node at (0,1.8) {Beliaev};
        \draw[phonon] (-2,0) -- (-1,0);
        \draw[phonon] ( 1,0) -- ( 2,0);
        \draw[->, phonon] (-1.5,0) -- ++(0.1,0);
        \draw[->, phonon] (1.5,0) -- ++(0.1,0);
        \node[vertex] at (-1,0) {};
        \node[vertex] at ( 1,0) {};
        \draw[phonon] (-1,0) arc[start angle=180, end angle=0, radius=1cm];
        \draw[phonon] ( 1,0) arc[start angle=0, end angle=-180, radius=1cm];
        \draw[->, phonon] (0,1) -- ++(0.1,0);
        \draw[->, phonon] (0,-1) -- ++(0.1,0);
        \node at (0,1.2) {$q,\omega_{1}$};
        \node at (0,-1.3) {$k{-}q,\omega_{2}$};
        \node at (-1.6,0.3) {$k,\omega$};
        \node at (1.5,0.3) {$k,\omega$};
      \end{scope}
    
      \begin{scope}[shift={(6,0)}] 
        \node at (0,1.8) {Landau};
        \draw[phonon] (-2,0) -- (-1,0);
        \draw[phonon] ( 1,0) -- ( 2,0);
        \draw[->, phonon] (-1.5,0) -- ++(0.1,0);
        \draw[->, phonon] (1.5,0) -- ++(0.1,0);
        \node[vertex] at (-1,0) {};
        \node[vertex] at ( 1,0) {};
        \draw[phonon] ( 1,0) arc[start angle=0, end angle=180, radius=1cm];
        \draw[phonon] (-1,0) arc[start angle=180, end angle=360, radius=1cm];
        \draw[->, phonon] (0,1) -- ++(-0.1,0);
        \draw[->, phonon] (0,-1) -- ++(0.1,0);
        \node at (0,1.3) {$q,\omega_{1}$};
        \node at (0,-1.3) {$k{+}q,\omega_{2}$};
        \node at (-1.6,0.3) {$k,\omega$};
        \node at (1.5,0.3) {$k,\omega$};
      \end{scope}
    
      \begin{scope}[shift={(12,0)}] 
        \node at (0,1.8) {Fusion};
        \draw[phonon] (-2,0) -- (-1,0);
        \draw[phonon] ( 1,0) -- ( 2,0);
        \draw[->, phonon] (-1.5,0) -- ++(0.1,0);
        \draw[->, phonon] (1.5,0) -- ++(0.1,0);
        \node[vertex] at (-1,0) {};
        \node[vertex] at ( 1,0) {};
        \draw[phonon] ( 1,0) arc[start angle=0, end angle=180, radius=1cm];
        \draw[phonon] (-1,0) arc[start angle=180, end angle=360, radius=1cm];
        \draw[->, phonon] (0,1) -- ++(-0.1,0);
        \draw[->, phonon] (0,-1) -- ++(-0.1,0);
        \node at (0,1.3) {$q,\omega_{1}$};
        \node at (0,-1.3) {$-k{-}q,\omega_{2}$};
        \node at (-1.6,0.3) {$k,\omega$};
        \node at (1.5,0.3) {$k,\omega$};
      \end{scope}
    \end{tikzpicture}
    } 
    \caption{Diagrammatic representation of the three damping processes contributing to the self-energy at one loop: Beliaev decay, Landau damping, and phonon fusion. Arrows indicate momenta and frequency flow.}
    \label{fig:diagrams}
\end{figure*}

The self-energy can be evaluated perturbatively by expanding the effective action \eqref{eq:Seff} in powers of the cubic and quartic interaction vertices. At leading order in each contribution, we obtain
\begin{equation}
    \Sigma(K) = \Sigma_3(K)+\Sigma_4(K)
\end{equation}
where
\begin{equation}
\begin{split}
    \Sigma_3(K) =&-\frac{1}{2}\int_QG(Q)G(K+Q)\Gamma^3_0(K,-K-Q,Q)\Gamma^3_0(-Q,K+Q,-K),\\
    \Sigma_4(K) =&~ \frac{1}{2}\int_QG(Q)\Gamma^4_0(Q,-Q,K,-K),
    \label{eq:Sigma34}
\end{split}
\end{equation}
with $Q\equiv(q,i\Omega_m)$. 
Since the quartic contribution $\Sigma_4(K)$ is independent of the external Matsubara frequency $\Omega_n$, it does not acquire an imaginary part upon analytic continuation and therefore does not contribute to the damping of the excitations. In the following, we thus focus exclusively on the cubic contribution $\Sigma_3(K)$.
The latter can be rewritten using the spectral representation of the Green functions, Eq.~\eqref{eq:SpectralG}, which leads to
\begin{equation}
    \Sigma(K)\simeq \Sigma_3(K) = \frac{1}{2m^2g^2}\int_Q\int_{\omega_1,\omega_2}\frac{B(q,\omega_1)}{\Omega_m^2+\omega_1^2}\frac{B(k+q,\omega_2)}{(\Omega_n+\Omega_m)^2+\omega_2^2}F(K,Q)
\end{equation}
where $\int_\omega\equiv\int_{-\infty}^\infty\text{d}\omega/2\pi$ and
\begin{equation}\begin{split}
    F(K,Q) \equiv &~-m^2g^2\Gamma^3_0(K,-K-Q,Q)\Gamma^3_0(-Q,K+Q,-K)\\
    =&~\left[\frac{k(k+q)\Omega_m}{1+q^2\xi^2}+\frac{q(k+q)\Omega_n}{1+k^2\xi^2}+\frac{kq(\Omega_n+\Omega_m)}{1+(k+q)^2\xi^2}\right]^2.
\end{split}\end{equation}
Note that $\Omega_n$ and $\Omega_m$ are discrete bosonic Matsubara frequencies, whereas $\omega_1$ and $\omega_2$ are continuous real frequencies.
The Matsubara sum over the internal frequency $\Omega_m$ can now be performed analytically \cite{Dupuis2023, Altland2010}, yielding
\begin{equation}\begin{split}
    \Sigma(K) =&~\frac{1}{2m^2g^2L}\sum_q\int_{\omega_1,\omega_2}B(q,\omega_1)B(k+q,\omega_2)\times\Bigg\{\frac{n(\omega_1)}{\omega_1}\frac{F(k,q,i\Omega_n,\omega_1)}{\omega_2^2-(\omega_1+i\Omega_n)^2}+\frac{n(\omega_2)}{\omega_2}\frac{F(k,q,i\Omega_n,\omega_2-i\Omega_n)}{\omega_1^2-(\omega_2-i\Omega_n)^2}\Bigg\}.
\end{split}\end{equation}
We next perform the analytic continuation $i\Omega_n\to\omega+i0^+$ to obtain the retarded self-energy. Its imaginary part can then be extracted using the Sokhotski-Plemelj formula, $1/(x\pm i0^+)=P\left(1/x\right)\mp i\pi\delta(x)$, where $P$ denotes the Cauchy principal value. This gives
\begin{equation}
\label{eq:Imsigma_full}
\begin{split}
    \operatorname{Im}\Sigma^R&(k,\omega) = \frac{1}{8\pi m^2g^2L}\sum_q\int_0^\infty\text{d}\omega_1\int_0^\infty\text{d}\omega_2\frac{B(q,\omega_1)B(k+q,\omega_2)}{\omega_1\omega_2}\\
    &\times\Big\{F(k,q,\omega,-\omega_1)(n(\omega_1)+n(\omega_2)+1)\delta(\omega-\omega_1-\omega_2)-F(k,q,\omega,\omega_1)(n(\omega_1)+n(\omega_2)+1)\delta(\omega+\omega_1+\omega_2)\\
    &+F(k,q,\omega,\omega_1)(n(\omega_1)-n(\omega_2))\delta(\omega+\omega_1-\omega_2)-F(k,q,\omega,-\omega_1)(n(\omega_1)-n(\omega_2))\delta(\omega-\omega_1+\omega_2)\Big\}.
\end{split}\end{equation}
The delta functions appearing in this expression enforce energy conservation for the different quasi-particle processes illustrated in Fig.~\ref{fig:diagrams} \cite{Beliaev1958,PitaevskiiStringari1997, Giorgini1998, Bighin2015, Micheli2022, Samokhin1998}.
Let us first consider the case of a positive external frequency, $\omega>0$. The first term in Eq.~\eqref{eq:Imsigma_full} describes the so-called Beliaev decay, whereby a quasi-particle decays into two lower-energy quasi-particles. This process involves both spontaneous and stimulated emission, as reflected by the corresponding Bose occupation factors.
The second term describes a ``fusion'' process, in which three quasi-particles are annihilated simultaneously. For $\omega>0$, energy conservation cannot be satisfied for this process, which therefore does not contribute to the damping. 
Finally, the last two terms describe Landau damping, whereby an incoming quasi-particle scatters off a thermally excited quasi-particle, producing a higher-energy excitation. Unlike Beliaev decay, this process requires thermal excitations and consequently vanishes in the zero-temperature limit.

For negative frequencies, $\omega<0$,  the interpretation of the first two terms is interchanged: the second term now describes Beliaev decay, whereas the first corresponds to a fusion process. The latter again does not contribute to the self-energy. Thus, irrespective of the sign of $\omega$, fusion processes are never resonant for a linear dispersion and do not contribute to the damping \cite{Buchhold2015, Duval2023, Duval2025, Alilou2026}.

\subsection{Quasi-particle damping rate}

From Eq.~\eqref{eq:Imsigma_full} and the definition \eqref{eq:defgamma} of the quasi-particle damping rate, we finally obtain,  at the one-loop level,
\begin{align}
\begin{aligned}
    \gamma(k,\omega)& =-\frac{g_k}{16\pi^2m^2g^2}\int_{-\infty}^\infty\text{d}q\int_0^\infty\text{d}\omega_1\int_0^\infty\text{d}\omega_2\frac{B(q,\omega_1)B(k+q,\omega_2)}{|\omega|\omega_1\omega_2}\times\\
    &\Big[F(k,q,|\omega|,\omega_1)(n(\omega_1)\!-\!n(\omega_2))\delta(\omega_2-\omega_1-|\omega|)+\frac12F(k,q,|\omega|,-\omega_1)(n(\omega_1)\!+\!n(\omega_2)\!+\!1)\delta(\omega_1+\omega_2-|\omega|)\Big].
\end{aligned}
\end{align}
In deriving this expression, we have used the symmetry property $F(k,q,-\omega,-\omega_1)=F(k,q,\omega,\omega_1)$ when treating frequencies $\omega<0$, and we have taken the continuum limit $L^{-1}\sum_q\rightarrow\int_{-\infty}^\infty\text{d}q/2\pi$. 
Performing the integration over $\omega_2$ yields 
\begin{widetext}
\begin{equation}\begin{split}
    \gamma(k,\omega) =-\frac{g_k}{16\pi^2 m^2g^2}&\int_{-\infty}^\infty\text{d}q\Bigg[\int_0^\infty\text{d}\omega_1B(q,\omega_1)B(k+q,|\omega|+\omega_1)\frac{F(k,q,|\omega|,\omega_1)}{|\omega|\omega_1(|\omega|+\omega_1)}(n(\omega_1)-n(|\omega|+\omega_1))\\
    &+\frac12\int_0^{|\omega|}\text{d}\omega_1B(q,\omega_1)B(k-q,|\omega|-\omega_1)\frac{F(k,-q,|\omega|,-\omega_1)}{|\omega|\omega_1(|\omega|-\omega_1)}(n(\omega_1)+n(|\omega|-\omega_1)+1)\Bigg].
\end{split}\end{equation}
\end{widetext}
Evaluating this quantity on-shell ($\omega=\epsilon_k$) at the Born level, i.e., replacing the spectral function $B(k,\omega)$ with its bare expression  $B_0(k,\omega)$, see Eq.~\eqref{eq:B0def}, yields energy constraints of the form $\delta(\epsilon_{k\mp q}\pm\epsilon_q-\epsilon_k)$ for $k,q > 0$. 
Within the linear-dispersion approximation, $\epsilon_k \simeq c|k|$, these constraints become singular, taking the form $\delta(0)$. Considering alternatively the full Bogoliubov dispersion yields a vanishing damping rate at $T=0$ \cite{Lange2012}. 
As shown in \cite{Micheli2022}, at finite temperature the Born damping rate remains nonzero in the limit $k\to 0$, which is inconsistent with the assumption of well-defined quasi-particles.
The Born approximation is therefore insufficient to describe quasi-particle damping in one dimension, and one usually has to resort to a resummation scheme to obtain a finite result. 
Following the approach first introduced by Andreev \cite{Andreev1980}, we adopt the self-consistent Born approximation. This amounts to using the dressed spectral function $B(k,\omega)$, given by Eq.~\eqref{eq:Bdressed}, in the one-loop expression for the damping rate. We thus obtain
\begin{widetext}
\begin{equation}\begin{split}
    \gamma(k,\omega) =-\frac{g_k}{16\pi^2m^2g^2}\int_{-\infty}^\infty\text{d}q\Bigg[
    &\int_0^\infty\text{d}\omega_1\frac{g_q\gamma(q,\omega_1)}{(\omega_1-\epsilon_q)^2+\gamma^2(q,\omega_1)}\frac{g_{k+q}\gamma(k+q,|\omega|+\omega_1)}{(|\omega|+\omega_1-\epsilon_{k+q})^2+\gamma^2(k+q,|\omega|+\omega_1)}\\
    &\times\frac{F(k,q,|\omega|,\omega_1)}{|\omega|\omega_1(|\omega|+\omega_1)}(n(\omega_1)-n(|\omega|+\omega_1))\\
    &+\frac12\int_0^{|\omega|}\text{d}\omega_1\frac{g_q\gamma(q,\omega_1)}{(\omega_1-\epsilon_q)^2+\gamma^2(q,\omega_1)}\frac{g_{k-q}\gamma(k-q,|\omega|-\omega_1)}{(|\omega|-\omega_1-\epsilon_{k-q})^2+\gamma^2(k-q,|\omega|-\omega_1)}\\
    &\times\frac{F(k,-q,|\omega|,-\omega_1)}{|\omega|\omega_1(|\omega|-\omega_1)}(n(\omega_1)+n(|\omega|-\omega_1)+1)
    \Bigg].
    \label{eq:gammakomega}
\end{split}\end{equation}
\end{widetext}
This expression provides the full damping rate as a function of both momentum and frequency, $(k,\omega)$, in the vicinity of the mass shell $\omega\simeq ck$, within the self-consistent Born approximation. In the following, we restrict ourselves to its analysis in the phononic regime $|k|\ll\xi^{-1}$, where  $g_k\simeq g$ and the dispersion relation becomes linear, $\epsilon_k\simeq c|k|$.

Equation~\eqref{eq:gammakomega} can be further simplified by exploiting the resonant character of the interaction. To this end, we first note that the damping rate is even in $k$, owing to the spatial inversion symmetry of the system. We can therefore restrict the calculation, without loss of generality, to positive external momenta, $k>0$. Then, we exploit the fact that the spectral functions are strongly peaked around the phonon dispersion relations. 
In both terms of Eq.~\eqref{eq:gammakomega}, the first spectral function is resonant at $\omega_1=c|q|$. Combining this condition with the fact that $\gamma(k,\omega)$ is peaked around the mass shell $|\omega|=ck$, the resonance of the second spectral function in the first term requires $ck+c|q|=c|k+q|$
which, for $k>0$, can only be satisfied for $q>0$. Similarly, in the second term, the resonance condition $ck-c|q|=c|k-q|$
requires $0<q<k$. We can thus restrict the momentum integration domains accordingly. 
In the vicinity of these resonances,  the interaction prefactors can be evaluated using the linear phonon dispersion.  
More precisely, approximating the frequencies entering the smooth vertex by their resonant phononic values, we obtain
\begin{equation}
\frac{F(k,\pm q,|\omega|,\pm\omega_1)}{|\omega|\omega_1(|\omega|\pm\omega_1)}
\simeq -\frac{9}{c}kq(k\pm q).
\label{eq:PhononVertex}
\end{equation}
Finally, since we focus on the finite-temperature regime $T\gg\epsilon_k$ where the relevant frequencies are small compared to the temperature, we can approximate the Bose occupation factors to their classical form $n(\omega)\simeq T/\omega$. 
Since these factors vary smoothly over the resonant regions, we evaluate them at the corresponding phonon energies, yielding:
\begin{align}
n(\omega_1)-n(|\omega|+\omega_1)
\simeq \frac{Tk}{cq(k+q)},\quad
n(\omega_1)+n(|\omega|-\omega_1)+1
\simeq \frac{Tk}{cq(k-q)}.
\end{align}

Substituting these approximations into Eq.~\eqref{eq:gammakomega}, we finally obtain the following self-consistent integral equation for the full frequency-dependent damping rate for $k>0$:
\begin{widetext}
\begin{equation}\begin{split}
    \gamma(k,\omega) \simeq \frac{9gTk^2}{16\pi^2 m^2c^2}\int_{-\infty}^\infty\text{d}\omega_1\Bigg\{&\int_0^\infty\text{d}q\frac{\gamma(q,\omega_1)}{(\omega_1-\epsilon_q)^2+\gamma^2(q,\omega_1)}\frac{\gamma(k+q,|\omega|+\omega_1)}{(|\omega|+\omega_1-\epsilon_{k+q})^2+\gamma^2(k+q,|\omega|+\omega_1)}\\
    &+\frac{1}{2}\int_0^{k}\text{d}q\frac{\gamma(q,\omega_1)}{(\omega_1-\epsilon_q)^2+\gamma^2(q,\omega_1)}\frac{\gamma(k-q,|\omega|-\omega_1)}{(|\omega|-\omega_1-\epsilon_{k-q})^2+\gamma^2(k-q,|\omega|-\omega_1)}\Bigg\},
    \label{eq:highTgkw}
\end{split}\end{equation}
\end{widetext}
where we have also extended the integration range over $\omega_1$ to the whole real axis, since the integrals are dominated by the narrow resonant region around $\omega_1=\epsilon_q>0$. 
While Eq.~\eqref{eq:highTgkw} has been derived for $k>0$, it is immediately extended to $k<0$ through the substitution $k\to|k|$,  exploiting the evenness property $\gamma(-k,\omega)=\gamma(k,\omega)$.

\subsection{On-shell phonon damping rate}
\label{Sec:gamma_os}

As a first simple application of Eq.~\eqref{eq:highTgkw}, it is instructive to consider the \emph{on-shell} phonon damping rate, defined as $\gamma_k^\text{os}\equiv \gamma(k,\omega=c|k|)$. We derive it for $k>0$, using $\gamma_k^\text{os}=\gamma_{-k}^\text{os}$.  To obtain a closed equation for this quantity, a commonly used approximation consists in replacing  \emph{all} momentum-frequency damping rates on the right-hand side of Eq.~\eqref{eq:highTgkw} by their respective on-shell values. For instance, we make the replacement $\gamma(k+q,|\omega|+\omega_1)\simeq \gamma_{k+q}^\text{os}$. Within this approximation, the integral over $\omega_1$ involves only products of Lorentzian functions and can be performed analytically. This leads to 
\begin{equation}
\begin{split}
    \gamma_k^\text{os} =\frac{9gTk^2}{16\pi m^2c^2}\Bigg[
\int_0^\infty~\frac{\text{d}q}{\gamma_q^\text{os}+\gamma_{k+q}^\text{os}}+\frac12\int_0^{k}~\frac{\text{d}q}{\gamma_q^\text{os}+\gamma_{k-q}^\text{os}}\Bigg]=\frac{9gTk^2}{32\pi m^2c^2}
\int_{-\infty}^\infty~\frac{\text{d}q}{\gamma_{q}^\text{os}+\gamma_{k-q}^\text{os}}.
    \label{eq:onshellgamma}
\end{split}\end{equation}
An analytical expression for $\gamma_k^\text{os}$ can then be obtained by seeking a power-law solution of the form $\gamma_k^\text{os}=\alpha^\text{os}|k|^\nu$. Substituting this Ansatz into Eq.~\eqref{eq:onshellgamma} and comparing the momentum dependence on both sides 
yields $\nu=3/2$, and 
\begin{equation}
\label{eq:gammak_Landau}
    \gamma_k^\text{os} = \frac{3}{4\pi m}\sqrt{\frac{I_\text{L}T}{2\rho_0\xi c}}|k|^{3/2},
\end{equation}
where 
\begin{equation}
    I_\text{L} = \frac{\pi}{2}\int_{-\infty}^\infty\frac{\text{d}x}{|x|^{3/2}+|1-x|^{3/2}} \simeq 6.13998.
\end{equation}
Equation~\eqref{eq:gammak_Landau} is known as the 1D Landau damping rate \footnote{In \cite{Alilou2026}, the same expression for the Landau damping rate was obtained, although with a different numerical prefactor arising from slight differences in the implementation of the on-shell approximation within the Keldysh formalism.}. It is characterized by the non-analytic momentum dependence $\propto |k|^{3/2}$, in stark contrast with the corresponding Landau damping rate in two and three dimensions, which scales linearly with momentum, $\gamma_k\propto k$ \cite{PitaevskiiStringari1997, ChungBhattacherje2009}. The characteristic exponent $3/2$ has been conjectured to be related to a KPZ dynamics of density fluctuations in the low-energy regime \cite{Beijeren2012, Kulkarni2013, Kulkarni2015}. We explore this connection in the next section by examining the full dynamic structure factor.

\section{Finite-temperature dynamic structure factor: results}

\subsection{Ansatz and scaling function}

We now return to the full expression \eqref{eq:highTgkw}, which must be solved numerically in order to obtain the dynamic structure factor. To this end, we follow the approach developed by Samokhin \cite{Samokhin1998} and later applied at zero temperature by Lange, Kopietz, and Kreisel \cite{Lange2012}. Specifically, we make the Ansatz \footnote{In the zero-temperature analysis of \cite{Lange2012}, an error in their self-consistent expression involving $w_-$, $(z-y)x^2/(1-x)^2$ instead of $(z-yx^2)/(1-x)^2$ at $T=0$, led to the incorrect conclusion that with the Ansatz \eqref{eq:Ansatz} the scaling function converges to a smooth function, whereas the correct result does not converge. In \cite{Samokhin1998}, an expression close to Eq.~\eqref{eq:highTgkw} was derived, but no numerical solution was attempted.}
\begin{equation}
\label{eq:Ansatz}
    \gamma(k,\omega) = \gamma_kf\left(\frac{|\omega|-c|k|}{\gamma_k}\right),
\end{equation}
where we take $\gamma_k=\alpha |k|^{3/2}$, motivated by the approximate result obtained in Sec.~\ref{Sec:gamma_os}. Both the prefactor $\alpha$ and the scaling function $f(z)$ are to be determined self-consistently. We further impose the normalization condition $f(0)=1$, ensuring that $\gamma_k\equiv\gamma(k,\omega=ck)$ coincides with the on-shell phonon damping rate. Note that although $\gamma_k$ is expected to be close to the value $\gamma_k^\text{os}$ obtained in Sec.~\ref{Sec:gamma_os}, solving Eq.~\eqref{eq:highTgkw} self-consistently within the Ansatz \eqref{eq:Ansatz} provides a more accurate estimate of $\gamma_k$, as it accounts for the full frequency dependence of the damping rate.

\begin{figure}[t!]
    \centering
    \includegraphics[width=0.5\linewidth]{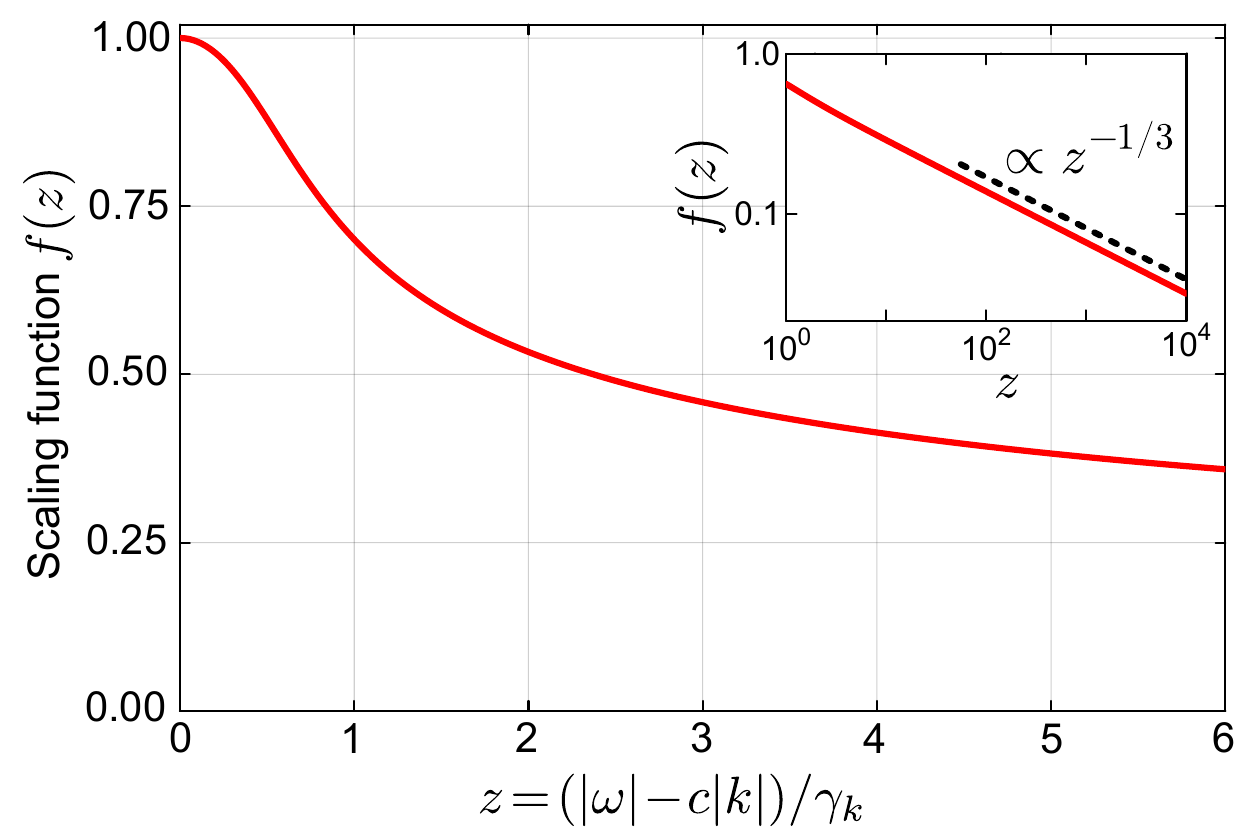}
    \caption{Scaling function $f(z)$, obtained by solving numerically Eq~\eqref{eq:fz}. The inset shows a zoom on the tail in logarithmic scale, which decays as $z^{-1/3}$.}
    \label{fig:fz}
\end{figure}

 We then introduce the dimensionless variables
\begin{equation}
    x \equiv \frac{q}{k},~y\equiv \frac{\omega_1-c|q|}{\gamma_q},~z\equiv\frac{|\omega|-c|k|}{\gamma_k},~w_\pm\equiv\frac{z\pm x^{3/2}y}{(1\pm x)^{3/2}}.
    \label{eq:xyzw}
\end{equation}
In terms of these variables, the integral equation \eqref{eq:highTgkw} takes the form
\begin{equation}
    f(z)=\frac{9gT}{16\pi^2m^2c^2\alpha^2}I_z[f]
\end{equation}
where
\begin{equation}
\begin{split}
  I_z[f]\equiv\int_0^\infty\frac{\text{d}x}{(1+x)^{3/2}}\int_{-\infty}^\infty\text{d}y\frac{f(y)}{y^2+f^2(y)}\frac{f(w_+)}{w_+^2+f^2(w_+)}+\frac{1}{2}\int_0^1\frac{\text{d}x}{(1-x)^{3/2}}\int_{-\infty}^\infty\text{d}y\frac{f(y)}{y^2+f^2(y)}\frac{f(w_-)}{w_-^2+f^2(w_-)}.
    \label{eq:Iz}
\end{split}
\end{equation}
The normalization condition $f(0)=1$ then imposes that
\begin{equation}
\label{eq:alphadef}
    \alpha = \frac{3}{4\pi m}\sqrt{\frac{I_0[f]T}{2\rho_0\xi c}},
\end{equation} 
while the scaling function $f$ satisfies the dimensionless self-consistent equation
\begin{equation}
    f(z) = \frac{I_z[f]}{I_0[f]},
    \label{eq:fz}
\end{equation}
which we solve numerically for $f$. Note that a reliable numerical evaluation requires careful treatment of the integrals over $x$ and $y$ in Eq.~\eqref{eq:Iz}, as detailed in Appendix~\ref{Sec:appendix}. 
The resulting scaling function is shown in Fig.~\ref{fig:fz}. It exhibits a slow algebraic decay at large frequencies, with $f(z)\propto |z|^{-1/3}$, as highlighted in the inset.
This asymptotic behavior can be understood directly from the integral equation \eqref{eq:Iz}. The dominant contribution comes from the region where both Lorentzian factors in the integrand are appreciable, namely where $y$ and $w_\pm$ are of order unity. For the second term, this condition cannot be satisfied at large $|z|$, since the integration range is restricted to $0<x<1$. This contribution is therefore subleading.
In contrast, the first term remains appreciable at large $|z|$ for $x\sim |z|^{2/3}$, as follows from the condition $w_+=O(1)$ with $y=O(1)$. Introducing $s=x/|z|^{2/3}$, the integration measure scales as
\begin{equation}
\frac{\mathrm{d}x}{(1+x)^{3/2}}
\sim |z|^{-1/3}\frac{\mathrm{d}s}{s^{3/2}}.
\end{equation}
The remaining integrals introduce no additional powers of $|z|$, yielding $I_z[f]\propto |z|^{-1/3}$ and hence, from Eq.~\eqref{eq:fz}, $f(z)\propto |z|^{-1/3}$.

The numerical resolution of Eq.~\eqref{eq:fz} also gives $I_0[f]\simeq5.63$.
Within the self-consistent scheme, this provides a more accurate estimate of the scattering rate than that obtained from Eq.~\eqref{eq:gammak_Landau}, which relies on a fully on-shell approximation. Specifically, we now find $\gamma_k=\alpha k^{3/2}$, with $\alpha$ defined by Eq.~\eqref{eq:alphadef}. Nevertheless, the value $I_0[f]\simeq 5.63$ remains close to $I_\text{L}=6.14$ that instead appears in Eq.~\eqref{eq:gammak_Landau}.

\subsection{Finite temperature dynamic structure factor and KPZ scaling}

\begin{figure}[h]
    \centering
    \includegraphics[width=0.5\linewidth]{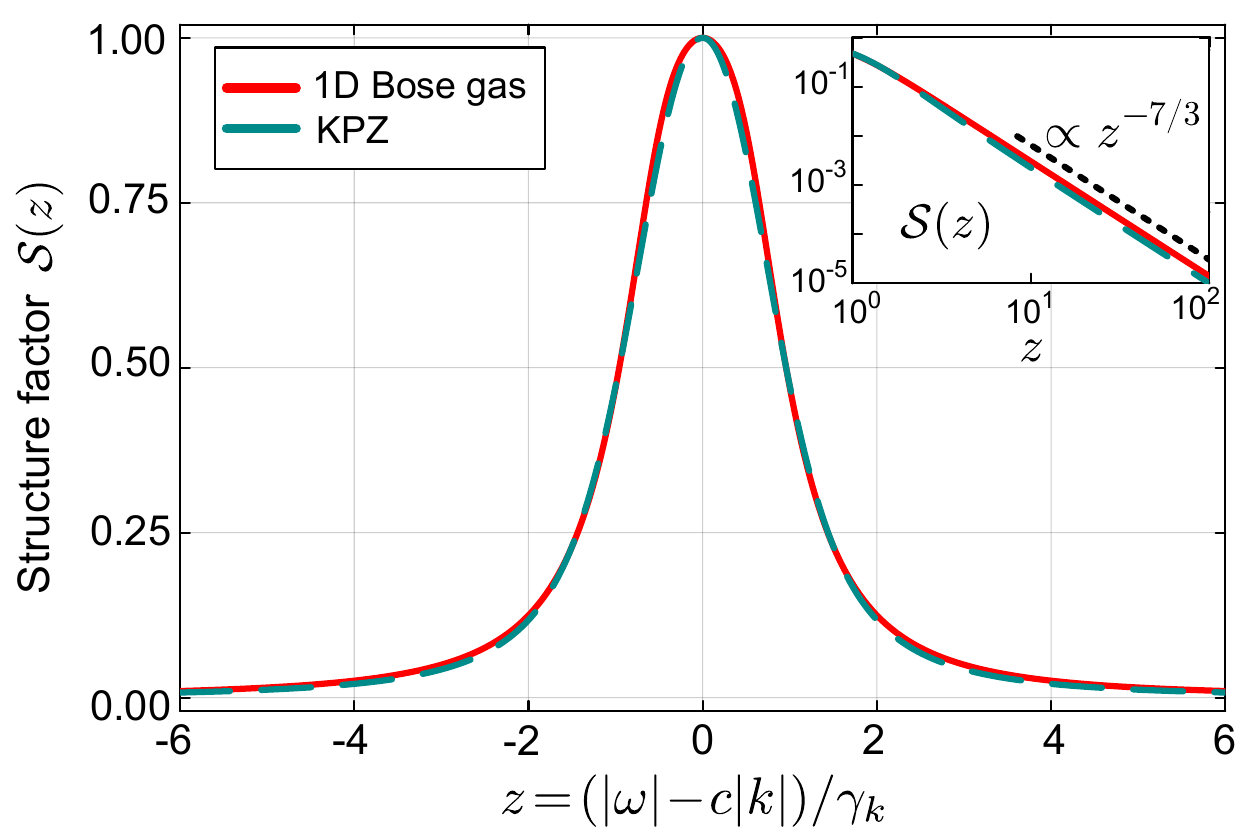}
    \caption{Dimensionless dynamic structure factor $\mathcal{S}(z)$ of the 1D Bose gas as a function of $z$, compared with the corresponding KPZ scaling function $\mathcal{S}_\text{KPZ}(z)$ defined in Eq.~\eqref{eq:SKPZ_num}. The scaling parameter is set to $r=1.86$, such that the two curves have the same width at half-maximum. The inset shows the same data on a logarithmic scale, highlighting the $|z|^{-7/3}$ tail.}
    \label{fig:Sz}
\end{figure}

We are now in position to derive the dynamic structure factor of the 1D Bose gas. Substituting Eq.~\eqref{eq:Ansatz} into Eq. \eqref{eq:Skw}, we obtain
\begin{equation}
    S(k,\omega) = \frac{T}{g\gamma_k}\mathcal{S}\left(\frac{|\omega|-c|k|}{\gamma_k}\right)=\frac{T}{g\alpha |k|^{3/2}}\mathcal{S}\left(\frac{|\omega|-c|k|}{\alpha |k|^{3/2}}\right),
    \label{eq:Sz}
\end{equation}
where
\begin{equation}
    \mathcal{S}(z) \equiv \frac{f(z)}{z^2+f^2(z)},
\end{equation}
and $\alpha$ given by Eq.~\eqref{eq:alphadef}.
The resulting dimensionless structure factor $\mathcal{S}(z)$ is shown  as the solid red curve in Fig. \ref{fig:Sz}.

Previous works \cite{Beijeren2012, Kulkarni2013, Kulkarni2015} have conjectured that the dynamic structure factor of the 1D Bose gas around the sound peak $\omega=c|k|$ can, in the finite-temperature (or ``Rayleigh-Jeans'') regime $T\gg\epsilon_k$,  be mapped onto the Fourier transform of the connected slope-slope correlation function of an effective KPZ height field $h(x,t)$: 
\begin{equation}
    S_\text{KPZ}(k,\omega)
    \equiv \int \mathrm{d}t~
     \mathrm{d}x~
    e^{i\omega t-ikx}
    \langle\partial_x h(x,t)\partial_{x}h(0,0)\rangle_c
    = \frac{1}{\lambda |k|^{3/2}}\mathring{f}\left(\frac{\omega}{\lambda|k|^{3/2}}\right).
\end{equation}
Here, $\mathring{f}(\omega) \equiv \int_{-\infty}^\infty \text{d}t~e^{i\omega t}\hat f_\text{KPZ}(|t|^{2/3})$, where $\hat f_\text{KPZ}$ is the Fourier transform of the stationary KPZ scaling function obtained by Pr\"ahofer and Spohn. Tabulated values of this function are available in Refs. \cite{PS2004,Github}. The parameter $\lambda$ sets the characteristic frequency scale of the KPZ spectrum and depends on the coefficients of the effective KPZ equation.

To test this correspondence within the microscopic theory of the 1D Bose gas developed in this work, we compare the dimensionless structure factor $\mathcal{S}(z)$, normalized such that $\mathcal{S}(0)=1$, with the corresponding KPZ scaling profile,
\begin{equation}
\label{eq:SKPZ_num}
    \mathcal{S}_\text{KPZ}(z) \equiv \frac{\mathring{f}(rz)}{\mathring{f}(0)}.
\end{equation}
This profile is likewise normalized to unity at the origin and is centered on the sound peak. The comparison involves a single rescaling parameter, $r=\alpha/\lambda$, which we choose such that $\mathcal{S}(z)$ and $\mathcal{S}_\text{KPZ}(z)$ have the same width at half-maximum. This yields $r\simeq 0.54$. 
The comparison is shown in Fig.~\ref{fig:Sz}, revealing a striking agreement between the overall shapes of the two curves. Moreover, both $\mathcal{S}(z)$ and $\mathcal{S}_{\text{KPZ}}(z)$ exhibit the same asymptotic decay, $a|z|^{-7/3}$, with their prefactors differing by only $28\%$. These results, obtained within a general low-energy framework for non-integrable Bose gases, complement previous comparisons based on classical-field simulations on lattices \cite{Kulkarni2015}. They provide strong evidence that the near-equilibrium dynamics of non-integrable 1D Bose gases belongs to the KPZ universality class.

Finally, while the density–density correlation function of the 1D Bose gas maps onto the slope–slope correlation function of the KPZ height field, it is natural to ask which correlation function of the Bose gas plays the role of the height–height correlator itself. In the KPZ problem, the corresponding correlation is given by \cite{PS2004, Canet2011}
\begin{equation}
    C_\text{KPZ}(k,\omega) 
    \equiv \int \mathrm{d}t~
     \mathrm{d}x~
    e^{i\omega t-ikx}
    \langle h(x,t)h(0,0)\rangle_c=|k|^{-2}S_\text{KPZ}(k,\omega)
    \propto
    \frac{1}{\lambda |k|^{7/2}} \mathring{f}\left(\frac{\omega}{\lambda|k|^{3/2}}\right).
\end{equation}
For the 1D Bose gas, the role of the KPZ height field is naturally played by the phase $\theta$. Its corresponding phase dynamic structure factor $S_{\theta\theta}$ therefore provides the natural counterpart of the KPZ height–height correlator. Indeed, we have
\begin{equation}
    S_{\theta\theta}(k,\omega)\propto |k|^{-7/2} \mathcal{S}\left(\frac{|\omega|-c|k|}{\gamma_k}\right),
\end{equation}
as follows from the continuity equation $\theta_K\propto \frac{\Omega_n}{k^2}\rho_K\simeq k^{-1}\rho_K$.

\section{Discussion: Mapping onto the KPZ mode-coupling equation}

The fact that the dynamic structure factor obtained from a quantum-field-theoretical approach to the 1D Bose gas is so accurately described by a KPZ profile suggests the existence of a deeper connection between the spectral properties of the non-integrable 1D Bose gas and the KPZ universality class. In this section, we explore this connection by showing that the self-consistent theory of phonon damping developed in the present work can actually be mapped onto the one-loop mode-coupling equation developed in Refs. \cite{Beijeren1985,Frey1996,Spohn2016} for the KPZ model.

To achieve this goal, we first decompose the spectral function into its two sound peaks, respectively centered at $\omega = ck$ and $\omega = -ck$, as
\begin{equation}
    B(k,\omega) \simeq \mathcal B(k,\omega-ck)+\mathcal B(-k,\omega+ck).
\end{equation}
Here, we have introduced the spectral function $\mathcal B$ associated with a single sound peak, which reduces to  $\mathcal B_0(k,\nu)=\pi g_k\delta(\nu)$ at the Gaussian level. Note that this function satisfies the normalization condition $\int_{-\infty}^\infty\text{d}\nu~\mathcal B(k,\nu) = \pi g_k$ and the symmetry relation $\mathcal B(-k,-\nu) = \mathcal B(k,\nu)$. 
Within this representation, the resonant approximation that led to Eq. \eqref{eq:highTgkw} can be understood as retaining only products of spectral peaks propagating in the same direction. More specifically, this amounts to the approximation $B(q,\omega_1)B(k\pm q,|\omega|\pm\omega_1) \simeq \mathcal B(q,\nu_1)\mathcal B(k\pm q,\nu\pm\nu_1)$, where we have introduced the frequency detunings $\nu=\omega-ck$ and $\nu_1=\omega_1-cq$. In terms of the single-peak spectral functions, Eq. \eqref{eq:highTgkw} can be rewritten as
\begin{equation}
    \gamma(k,ck+\nu) \simeq \frac{9Tk^2}{16\pi^2 m^2c^2g^2}\int_{-\infty}^{\infty}\text{d}\omega_1\left(\int_0^\infty\text{d}q~\mathcal B(q,\nu_1)\mathcal B(k+q,\nu+\nu_1)+\frac12\int_0^{k}\text{d}q~\mathcal B(q,\nu_1)\mathcal B(k-q,\nu-\nu_1)\right).
\end{equation}
We now split the first term into two equal contributions and perform the changes of variables $q\to -q$, $\nu_1\to-\nu_1$ in one of them, and $q\to q-k$, $\nu_1\to\nu_1-\nu$ in the other. Using $\mathcal B(-k,-\nu)=\mathcal B(k,\nu)$, we can then combine the two contributions and rewrite the damping rate as
\begin{equation}
    \gamma(k,ck+\nu) = \frac{9Tk^2}{32\pi^2m^2c^2g}\int_{-\infty}^\infty\text{d}q\int_{-\infty}^\infty\text{d}\omega_1~\mathcal B(q,\nu_1)\mathcal B(k-q,\nu-\nu_1),
\end{equation}
To express this convolution in the time domain, we use the Fourier representation
\begin{equation}
    \mathcal B(k-q,\nu-\nu_1) = \frac{1}{2\pi}\int_{-\infty}^\infty\text{d}\nu_2\int_{-\infty}^\infty\text{d}t~e^{i(\nu-\nu_1-\nu_2)t}\mathcal B(k-q,\nu_2).
\end{equation}
This yields
\begin{equation}
    \gamma(k,ck+\nu) = \frac{9gTk^2}{32\pi m^2c^2}\int_{-\infty}^\infty\text{d}q\int_{0}^\infty\text{d}t~e^{i\nu t}\mathcal B(q,t)\mathcal B(k-q,t),
    \label{eq:gammamc}
\end{equation}
where we have introduced the normalized Fourier transform $\mathcal B(k,t) = \int_{-\infty}^\infty\text{d}\nu~e^{-i\nu t}\mathcal B(k,\nu)/\pi g_k$, such that $\mathcal B(k,0)=1$.

To find a closed equation for $\mathcal B$, we now need to express $\gamma$ as a function of $\mathcal B$, which we achieve by using the Dyson equation \eqref{eq:Dyson}.
In the vicinity of the resonance at $\omega=ck$, the spectral representation \eqref{eq:SpectralG} of the Green's function reduces to
\begin{equation}
    G^R(k,ck+\nu) = \frac{ig}{2ck}\int_0^\infty\text{d}t~e^{i\nu t}\mathcal B(k,t).
    \label{eq:GRres}
\end{equation}
In the same approximation, $[G^R_0(k,ck+\nu)]^{-1}\simeq-2ck\nu/g$, so that the Dyson equation \eqref{eq:Dyson} therefore reads
\begin{equation}
    \frac{2ck}{g}\left[-\nu-i\gamma(k,ck+\nu)\right]G^R(k,ck+\nu)=1.
\end{equation}
Substituting Eqs. \eqref{eq:gammamc} and \eqref{eq:GRres} into this equation and using $mc^2=g\rho_0$, we obtain
\begin{equation}
    -i\nu\int_{0}^\infty\text{d}t~e^{i\nu t}\mathcal B(k,t)+\frac{9Tk^2}{16m\rho_0}\int_{0}^\infty\text{d}t\int_{0}^\infty\text{d}s~e^{i\nu(t+s)}\int_{-\infty}^\infty\frac{\text{d}q}{2\pi}~\mathcal B(k,t)\mathcal B(q,s)\mathcal B(k-q,s)=1.
\end{equation}
Integrating the first term by parts and using the normalization $\mathcal B(k,0)=1$, we arrive at
\begin{equation}
    \int_0^\infty\text{d}t~e^{i\nu t}\partial_t\mathcal B(k,t) = -\frac{9Tk^2}{16m\rho_0}
    \int_0^\infty\text{d}t\int_0^\infty\text{d}s~e^{i\nu(t+s)}\int_{-\infty}^\infty\frac{\text{d}q}{2\pi}~\mathcal B(k,t)\mathcal B(q,s)\mathcal B(k-q,s).
\end{equation}
On the right-hand side, we now change the time variable $t\to t-s$. Identifying the Fourier transforms on both sides, we finally obtain the following self-consistent equation:
\begin{equation}
    \partial_t\mathcal B(k,t)=-\frac{9Tk^2}{16m\rho_0}\int_0^t\text{d}s~\mathcal B(k,t-s)\int_{-\infty}^\infty\frac{\text{d}q}{2\pi}~\mathcal B(q,s)\mathcal B(k-q,s),
    \label{eq:mc}
\end{equation}
with $\mathcal B(k,0)=1$. Note that, although Eq. \eqref{eq:mc} has been derived here starting from the phonon damping rate $\gamma(k,\omega)$ while neglecting the real part of the self-energy, the same equation can also be obtained directly from the analytic continuation of the full one-loop self-energy \eqref{eq:Sigma34}, in the resonant, low-energy regime, keeping both the real and imaginary parts.

Observing that $\mathcal{B}(k,\omega) \propto S(k,\omega)$, as follows from Eqs. \eqref{eq:Bdressed} and \eqref{eq:Skw}, we recognize that Eq. \eqref{eq:mc} is precisely the mode-coupling equation governing the normalized stationary slope correlator $S_\text{KPZ}(k,t)$ of the KPZ equation in the long-wavelength, long-time regime \cite{Beijeren2012,Beijeren1985,Frey1996,Spohn2016,Colaiori2001}:
\begin{equation}
    \partial_t S_\text{KPZ}(k,t)=
    -2G^2k^2\int_0^t\text{d}s~S_\text{KPZ}(k,t-s) \int_{-\infty}^\infty\frac{\text{d}q}{2\pi}~S_\text{KPZ}(q,s)S_\text{KPZ}(k-q,s),
    \label{eq:KPZmc}
\end{equation}
where the correspondence is established through the identifications
\begin{equation}
    S_\text{KPZ}(k,t)=\frac{T}{g^2}\mathcal B(k,t),\qquad G=\frac{3g^2}{4T}\sqrt{\frac{T}{2m\rho_0}}.
\end{equation}
The mode-coupling approximation underlying Eq.~\eqref{eq:KPZmc} describes the relaxation of hydrodynamic modes through their nonlinear interactions. It amounts to a self-consistent one-loop approximation, in which the self-energy is evaluated using fully dressed propagators while the interaction vertices are kept at their bare values \cite{Frey1996}. In this respect, its application to the KPZ equation is analogous to the self-consistent Born approximation employed for the 1D Bose gas.

Remarkably, although the two approaches are based on distinct approximate schemes, the KPZ mode-coupling theory and the hydrodynamic description of the 1D Bose gas ultimately lead to the same dynamical equation. This agreement provides strong evidence that the connection between the 1D Bose gas and the KPZ universality class is not merely coincidental, but rather reflects an underlying fundamental correspondence.



\section{Conclusion}

In this work, we have investigated the finite-temperature dynamics of weakly interacting, non-integrable one-dimensional Bose gases within a microscopic hydrodynamic framework. Starting from the Popov density-phase action, we have computed the phonon self-energy within a self-consistent Born approximation. This approach allows us to recover the anomalous scaling of the phonon linewidth, $\gamma_k\propto |k|^{3/2}$, and, beyond this scaling law, to determine the full frequency dependence of the dynamic structure factor through a self-consistent integral equation.

The numerical solution of this equation reveals a remarkable agreement with the stationary KPZ scaling function of Prähofer and Spohn. In particular, the agreement extends beyond the phonon peak and captures the characteristic $|\omega|^{-7/3}$ algebraic tail. Furthermore, by exploiting the relation between density and phase fluctuations, we established a correspondence between the density and phase correlation functions of the Bose gas and, respectively, the slope-slope and height-height correlations of the KPZ interface. We have further shown that this agreement is no coincidence, as the self-consistent Born approximation of the thermal Bose gas can be mapped exactly on the mode-coupling approximation of KPZ. These results strongly support the conjecture of the emergence of KPZ universality in the near-equilibrium dynamics of non-integrable one-dimensional Bose gases.

An interesting direction for future work would be to investigate this connection at the level of renormalization-group approaches. This could shed light on the mechanisms underlying the common universal behavior of the 1D Bose gas and the KPZ equation, and provide a deeper understanding of the emergence of KPZ scaling from microscopic quantum hydrodynamics. Another open question concerns the crossover between integrable and non-integrable dynamics. In particular, it would be interesting to understand how the KPZ regime emerges as integrability is progressively broken, and to identify the relevant crossover scales governing the transition from integrable dynamics to universal KPZ behavior. 

\section{Acknowledgments}

The authors are grateful to Frederick Del Pozo for discussions at an early stage of this work. GB was supported in part by the Région Hauts-de-France. We have benefited from the financial support of the Grant No.~ANR-24-CE30-6695 FUSIoN, ANR-24-CE47-4949 UniQ-RingS and ANR-23-PETQ-0001 Dyn1D under the title of France 2030. 

\appendix
\section{Numerical resolution of the self-consistent equation}
\label{Sec:appendix}

In this appendix, we describe the numerical method used to solve the self-consistent equation \eqref{eq:fz}. To facilitate the numerical integrations, we first introduce a few changes of variables in Eq.~\eqref{eq:Iz} before implementing it numerically.

To begin with, the integrand of the first term in Eq.~\eqref{eq:Iz} decays slowly as $x^{-3/2}$ for $x\rightarrow\infty$. Consequently, truncating the integration domain at a finite upper cutoff may introduce a non-negligible error in the numerical evaluation of the integral. To circumvent this issue, we perform the change of variables $u = (1+x)^{-1/2}$ (changing accordingly  $w_+ = u^3z+(1-u^2)^{3/2}y$). This allows us to map the semi-infinite integration domain onto the finite interval $[0,1]$:
\begin{equation}
    \int_0^\infty\frac{\text{d}x}{(1+x)^{3/2}} \rightarrow 2\int_0^1\text{d}u.
\end{equation}

The second term of Eq.~\eqref{eq:Iz} does not suffer from this issue, since its integration domain over $x$ is already bounded between 0 and 1. However, although the integrand is well defined over this domain, the factor $1/(1-x)^{3/2}$ diverges as $x\to 1$, leading to numerical difficulties. To circumvent this problem, we perform a change of integration variable from $y$ to $w_-$ in the inner integral, using Eq.~\eqref{eq:xyzw} to write
$y=(z-(1-x)^{3/2}w_-)/x^{3/2}$. 
One can then show that $J(x) = J(1-x)$, where
\begin{equation}
    J(x) = \frac{1}{(1-x)^{3/2}}\int_{-\infty}^\infty\text{d}y\frac{f(y)}{y^2+f^2(y)}\frac{f(w_-)}{w_-^2+f^2(w_-)}
\end{equation}
denotes the integrand of the second term with respect to $x$. 
This symmetry implies that the contributions from the intervals $[0,1/2]$ and $[1/2,1]$ are identical. We can therefore replace the integration over the full interval $[0,1]$ by twice the integration over $[0,1/2]$, thereby avoiding the numerical singularity at $x=1$.
With these two changes of variables, the integral equation \eqref{eq:fz} is now readily amenable to numerical solution. To accurately resolve the peaks of the $y$ integrands in both terms of Eq.~\eqref{eq:Iz}, we split the integration domain into three subintervals by introducing integration boundaries around the peak locations, $y = 0$ and $w_\pm = 0$. We then use a tanh–sinh quadrature scheme to perform the numerical integrations.

The procedure consists of choosing an initial guess  $f_0(z)$, and then iteratively updating it according to $f_n(z)=(1-\eta) f_{n-1}(z)+\eta I_z[f_{n-1}]/I_0[f_{n-1}]$ until convergence is reached. Here, $\eta$ is a mixing parameter introduced to ensure the convergence of the iterative scheme. We set $\eta=1/2$ in our calculations. The iteration is terminated when the relative difference between two successive iterates, $|f_n(z)-f_{n-1}(z)|/f_{n-1}(z)$, falls below a prescribed tolerance of $10^{-5}$ at every point of the numerical $z$-grid.
As initial conditions for the iteration, we have considered both Gaussian and Lorentzian profiles with different widths, and verified that all of them converge to the same solution. We have also checked the robustness of our results by varying both the numerical integration parameters and the initial conditions, finding that the results remain stable to within $10^{-5}$.
The code used for this work is publicly available in Ref. \cite{Github}.

\bibliography{biblio}

\end{document}